%% file: main.tex
\documentclass[10pt,twocolumn,letterpaper]{article}

\usepackage[margin=0.75in]{geometry}
\usepackage{graphicx}
\usepackage{xcolor}

\input{preamble}

\providecommand{\etal}{\emph{et al.}\xspace}

\definecolor{linkblue}{rgb}{0.21,0.49,0.74}
\usepackage[pagebackref,breaklinks,colorlinks,allcolors=linkblue]{hyperref}
\usepackage[capitalize]{cleveref}

\title{CoFUSE-MIL: Consensus-Guided Multi-Foundation Model Fusion for Reliable Whole-Slide Classification}

\author{
Yuqian Wang$^{1}$,
Yekai Shen$^{1}$,
Zishun Liao$^{1}$,
Wenting Chen$^{2}$,
Rui Yan$^{1}$,
S Kevin Zhou$^{1}$,
Qingsong Yao$^{3}$\\[6pt]
\small $^{1}$University of Science and Technology of China \quad
$^{2}$Stanford University \quad
$^{3}$Renmin University of China
}
\date{}

\begin{document}
\maketitle

\input{fig/teaser}
\input{sec/0_abstract}
\input{sec/1_intro}
\input{sec/2_related}
\input{sec/3_method}
\input{sec/4_experiments}

\input{sec/5_conclusion}
\newpage
\input{sec/llm_usage}
{
\small
\bibliographystyle{unsrt}
\bibliography{main,references_additional}
}


\end{document}

%% file: preamble.tex
\usepackage[T1]{fontenc}

\usepackage{cuted}      
\usepackage{currfile}   
\usepackage{caption}    
\usepackage{amsmath,amssymb,bm}
\usepackage{booktabs}
\usepackage{multirow}
\usepackage{array}
\usepackage{xspace}
\usepackage{enumitem}
\setlist{nosep,leftmargin=*}

\newcommand{\ours}{\algname\xspace}

\newcommand{\algname}{CoFUSE-MIL}

\newsavebox{\compacttablebox}
\newcommand{\fitTable}[1]{%
  \sbox{\compacttablebox}{#1}%
  \ifdim\wd\compacttablebox>\linewidth
    \resizebox{\linewidth}{!}{\usebox{\compacttablebox}}%
  \else
    \usebox{\compacttablebox}%
  \fi}
\newcommand{\scorestd}[2]{\mbox{#1\,$\pm$\,#2}}

\newcommand{\beheading}[1]{\par\noindent\textbf{#1}\enspace\ignorespaces}

%% file: fig/teaser.tex
\begin{figure*}[h]
    \centering
    \includegraphics[width=\textwidth]{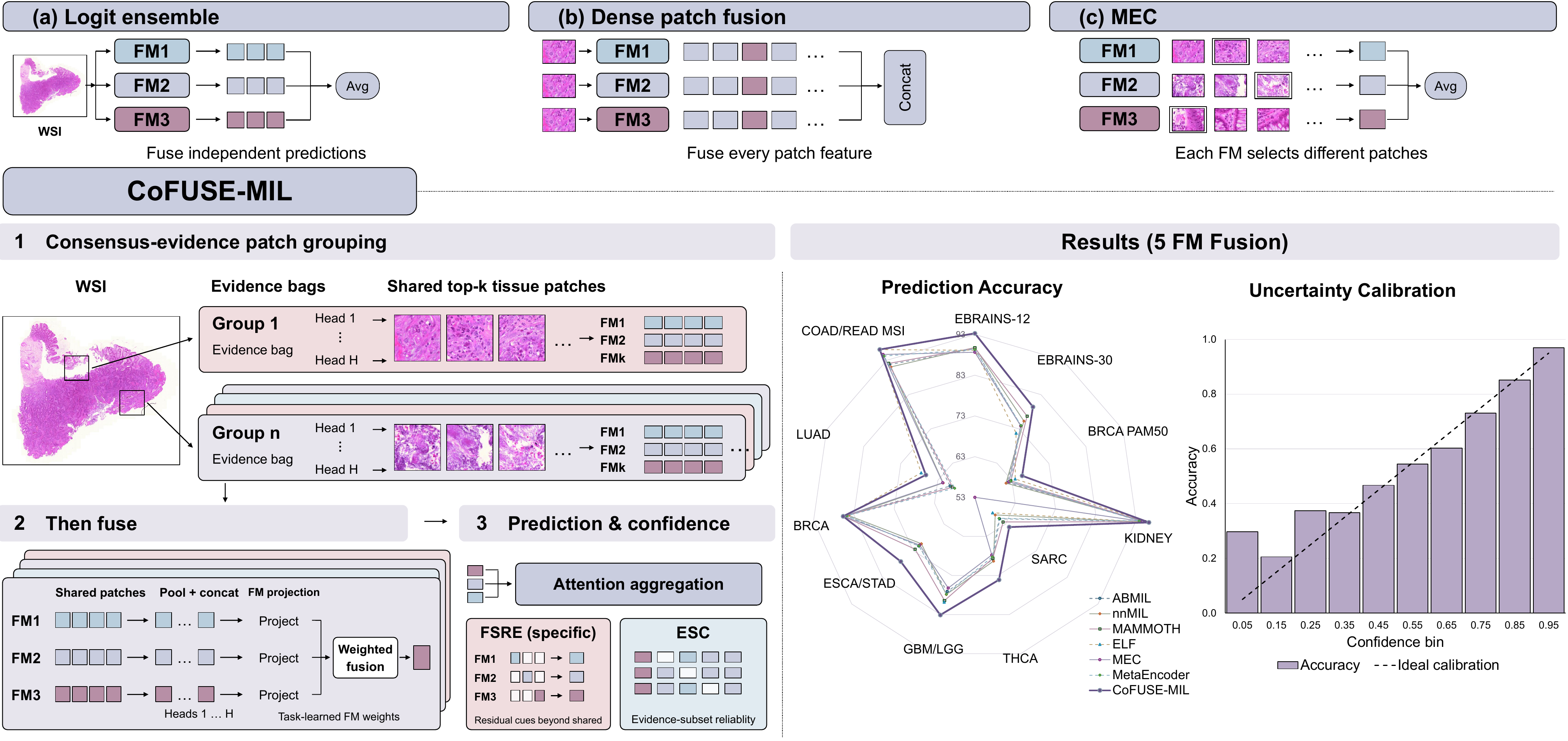}
    \caption{
    \textbf{Overview of CoFUSE-MIL.}
    \textbf{Top:} Comparison of multi-FM fusion strategies.
    Logit ensembling combines independent predictions, dense patch fusion integrates all patch features, and MEC selects discriminative patches independently for each FM.
    \textbf{Bottom:} CoFUSE-MIL organizes diverse tissue evidence into representative patch groups through consensus-guided selection. Within each group, heterogeneous FMs fuse their representations over shared tissue supports, followed by slide-level aggregation and complementary residual refinement (FSRE). Evidence Stability Calibration (ESC) further supports reliable uncertainty estimation.
    \textbf{Right:} Classification performance and confidence calibration demonstrate the effectiveness of our framework.
    }
    \label{fig:teaser}
    \vspace{-3mm}
\end{figure*}

%% file: sec/0_abstract.tex
\begin{abstract}
Pathology foundation models (FMs) provide heterogeneous representations of whole-slide images (WSIs), offering complementary perspectives on diverse tissue morphologies. However, effectively integrating these representations remains challenging: slide-level ensembling overlooks cross-FM interactions, while dense patch-level fusion must handle numerous high-dimensional features. We propose \algname{}, a consensus-guided multi-FM fusion framework that organizes diagnostic evidence at the patch-group level. First, Consensus-Evidence Patch Grouping (CEPG) identifies representative patches of shared interest across FMs, capturing evidence from diverse tissue morphologies while fusing heterogeneous representations over shared tissue supports. Second, FM-Specific Residual Evidence (FSRE) explores information not adequately captured by the shared groups, extracting complementary residual evidence to refine the consensus prediction.
Finally, Evidence Stability Calibration (ESC) averages predictions over randomly retained evidence-group subsets and derives confidence from the resulting probability distribution.
Together, these designs leverage the complementary strengths of heterogeneous FMs through patch-group-level evidence fusion, supporting WSI classification and uncertainty quantification.
Experiments across 15 tasks spanning 11 dataset groups demonstrate that \algname{} improves balanced accuracy by an average of 2.87 percentage points over the strongest reported baseline on eight subtyping tasks. Notably, our method achieves the best uncertainty calibration among competing approaches while maintaining accurate and reliable predictions.
.

\end{abstract}

%% file: sec/1_intro.tex
\section{Introduction}
\label{sec:intro}

Whole-slide images (WSIs) are central to cancer diagnosis, supporting tumor subtyping, biomarker prediction, and prognosis \cite{campanella2019clinical,lu2021clam,bera2019digital,kather2019msi}. Modern computational pathology extracts tile features with pathology foundation models (FMs) and aggregates them through multiple instance learning (MIL) \cite{ilse2018attention,lu2021clam}. Recent FMs such as UNI, Virchow2, CONCH, Prov-GigaPath, and H-optimus-0 learn strong transferable representations \cite{chen2024uni,zimmermann2024virchow2,lu2024conch,xu2024gigapath,saillard2024hoptimus0}. Because they differ in pretraining data and objectives, their features offer complementary views of the same tissue, with task-dependent performance observed in foundation-model benchmarks~\cite{bareja2026benchmark}.

Combining heterogeneous FMs is therefore a natural way to improve WSI analysis. Slide-level logit ensembling fuses predictions after independent aggregation and ignores cross-FM interactions at the patch level, whereas patch-level fusion permits such interactions but must handle thousands of high-dimensional, heterogeneous features per slide. Recent methods are more selective: MEC lets each FM identify its own discriminative patches \cite{chen2026mec}, and FuseCPath selects representative patches through multi-view clustering \cite{yang2025fusecpath}. Yet the FMs are still not asked to agree on which tissue matters, so the fused evidence may come from different patches for different FMs. This raises a fundamental question: \textit{at which granularity should heterogeneous FM representations be integrated, so that the FMs describe the same tissue and still contribute complementary evidence?}

A WSI contains diverse tissue patterns, ranging from tumor epithelium to stromal and immune components, each potentially contributing different diagnostic cues. Recent advances in WSI representation learning suggest that such morphological heterogeneity can be captured through compact representations: WSISum shows that a small subset of patches can preserve substantial diagnostic information \cite{wang2026wsisum}, while PANTHER and MAMMOTH use prototype-based aggregation to represent diverse tissue morphologies \cite{song2024panther,mammoth2026}. FOCUS similarly studies adaptive visual compression for WSI classification~\cite{guo2025focus}.
These observations motivate \textbf{patch groups} as an intermediate fusion granularity, allowing heterogeneous FMs to fuse evidence within representative groups of diverse tissue patches.
We therefore propose \textbf{Consensus-Evidence Patch Grouping} (CEPG), where multiple attention heads within each group independently select their top-K patches based on consensus relevance scores across FMs. Within each head, all FMs aggregate features from the same selected patches, which are then fused into a group-level evidence representation. Finally, aggregating these group-level representations captures evidence from diverse tissue morphologies and produces a comprehensive WSI representation for downstream prediction.

Shared evidence, however, is not necessarily complete evidence. While CEPG captures shared evidence from representative tissue patterns through cross-FM consensus, some discriminative cues may be more strongly emphasized by individual FMs and remain insufficiently represented in the shared groups. Simply introducing independent FM branches may recover these cues, but also risks duplicating information already captured by the consensus. To address this, we introduce \textbf{FM-Specific Residual Evidence} (FSRE), which seeks complementary evidence beyond the shared representation. Specifically, we reconstruct each FM's patch features from the consensus groups and compute residuals to characterize information not adequately explained by the shared evidence. FM-specific prototypes then identify informative patches from each FM's residual features, extracting complementary residual evidence beyond the shared consensus. This evidence supplements the consensus representation with additional diagnostic information for slide-level prediction.

Beyond accuracy, clinical WSI analysis requires reliable uncertainty quantification: overconfident errors may lead to incorrect diagnoses or treatment decisions, whereas accurate estimates flag ambiguous cases for selective prediction and expert review, improving the safety and trustworthiness of AI-assisted diagnosis \cite{dolezal2022uncertainty,olsson2022conformal}. Calibration and selective prediction capture complementary aspects of uncertainty quantification~\cite{guo2017calibration,geifman2017selective}. Our shared patch groups provide repeated evidence subsets for estimating confidence. We therefore introduce \textbf{Evidence Stability Calibration} (ESC) to average predictions over 100 subsets, each retaining 90\% of the groups, and derive confidence from the maximum averaged class probability. This evidence-based averaging uses a frozen shared model and requires no fitted calibration map, unlike post-hoc probability transformations~\cite{kull2019dirichlet}.

Together, we propose \algname{}, a consensus-guided multi-FM fusion framework that integrates complementary tissue evidence at the patch-group level while enabling reliable uncertainty quantification. On 15 tasks in 11 dataset groups spanning tumor subtyping and biomarker prediction, \algname{} improves BAcc by 2.87 percentage points on average over the strongest reported baseline for each of the eight subtyping tasks. Our method also achieves the strongest overall uncertainty quantification among the compared methods, with the lowest mean ECE (7.39\%) and highest mean AUC-C (83.89\%) across the nine dataset groups shared by all methods. We further examine CEPG and FSRE through component ablations.

Our contributions are summarized as follows:
\begin{itemize}
    \item We propose \algname{}, a patch-group-level multi-FM fusion framework that bridges dense patch-level fusion and slide-level ensembling, enabling heterogeneous FMs to integrate diagnostic evidence across diverse tissue morphologies.

    \item We introduce Consensus-Evidence Patch Grouping (CEPG) to capture diverse tissue evidence through representative patch groups and fuse FM representations over shared tissue supports. FM-Specific Residual Evidence (FSRE) further identifies complementary residual evidence beyond the shared consensus.

    \item We develop Evidence Stability Calibration (ESC), which uses the stability of diverse evidence in the shared branch to support uncertainty quantification.

    \item Experiments across tumor subtyping and biomarker prediction tasks demonstrate accurate and reliable predictions with significant performance improvements among the compared methods.
\end{itemize}

%% file: sec/2_related.tex
\section{Related Work}
\label{sec:related}

\subsection{Pathology Foundation Models}

Pathology foundation models (FMs) learn transferable tile representations from large histology collections. UNI, Virchow, Virchow2, and H-optimus-0 are trained with self-supervised objectives \cite{chen2024uni,vorontsov2024virchow,zimmermann2024virchow2,saillard2024hoptimus0}, CONCH aligns tiles with biomedical text through image--caption contrastive learning \cite{lu2024conch}, and Prov-GigaPath additionally pretrains a slide encoder over whole-slide context \cite{xu2024gigapath}. Their differences in data, objectives, and architectures yield heterogeneous representations with task-dependent strengths, as reflected in recent cross-model benchmarking \cite{bareja2026benchmark}. We fuse several FMs rather than choosing one.

\subsection{Multiple Instance Learning for WSIs}

Multiple instance learning (MIL) aggregates tile embeddings into slide-level predictions under slide-level supervision. ABMIL learns attention weights over instances \cite{ilse2018attention}, CLAM adds instance-level clustering constraints \cite{lu2021clam}, DSMIL combines a critical-instance stream with an attention stream \cite{li2021dsmil}, TransMIL models instance correlations with self-attention \cite{shao2021transmil}, and DTFD-MIL distills features from pseudo-bags \cite{zhang2022dtfd}. nnMIL improves MIL training through random patch and feature sampling and ensembles sliding-window predictions at inference \cite{luo2025nnmil}. Another line compresses a slide into a few morphological units: PANTHER summarizes tissue with unsupervised prototypes \cite{song2024panther}, MMP uses such prototypes as compact tokens for multimodal integration \cite{song2024mmp}, WSISum selects a small set of representative patches \cite{wang2026wsisum}, and MAMMOTH replaces the task-specific linear layer of MIL with slot pooling and low-rank experts \cite{mammoth2026}. We extend prototype-based patch groups to fuse multiple encoders from foundation models.

\subsection{Multi-Foundation-Model Fusion}

Multi-FM fusion combines complementary encoder representations~\cite{xiao2026adafusion}. Prediction-level ensembles average the slide probabilities of independently trained per-FM models \cite{lakshminarayanan2017deepensembles}; they are simple and strong, but the FMs never interact at the tile level. FM$^2$ disentangles the representations of multiple FMs into consensus and divergence components \cite{yu2026fm2}. MEC trains one MIL expert per FM, lets each expert select its most discriminative tiles, and combines the selected features with the experts' predictions \cite{chen2026mec}. FuseCPath filters discriminative patches by multi-view clustering, re-embeds them with a transformer, and fuses slide-level FMs through collaborative distillation \cite{yang2025fusecpath}. \algname{} instead fuses FM evidence at the level of patch groups: the FMs jointly select which patches each group contains, and every FM contributes its own features from the same group. FM-specific evidence is then recovered as the residual with respect to this shared evidence.

\subsection{Uncertainty Quantification in Pathology}

Reliable uncertainty estimates help flag diagnostic errors and route cases to expert review. Dolezal \etal estimate uncertainty with Monte Carlo dropout \cite{gal2016dropout} and derive confidence thresholds from the training data \cite{dolezal2022uncertainty}, while Olsson \etal use conformal prediction to flag unreliable prostate-biopsy predictions \cite{olsson2022conformal}. Within MIL, Bayes-MIL treats attention probabilistically \cite{cui2023bayesmil} and RPMIL represents each bag by a feature distribution \cite{zhao2025rpmil}, while deep ensembles measure disagreement among independently trained models \cite{lakshminarayanan2017deepensembles}. Our Evidence Stability Calibration assesses prediction reliability across diverse combinations of shared evidence groups to support uncertainty quantification.

%% file: sec/3_method.tex

\subsection{Overview and Problem Formulation}
\label{sec:method_overview}

Given a whole-slide image (WSI) containing $N$ tissue patches, we extract patch features using $M$ pretrained pathology foundation models (FMs), denoted as $\mathcal{X}=\{X^m\}_{m=1}^{M}$, where $X^m\in\mathbb{R}^{N\times d_m}$. Patches are spatially matched across FMs to ensure that their features correspond to the same tissue locations. Motivated by low-dimensional feature modeling~\cite{xiong2026mrblock}, we apply FM-specific principal component analysis (PCA)~\cite{jolliffe2016pca} to reduce heterogeneous feature dimensions to a common dimension $d$.

Our framework first constructs shared diagnostic evidence through Consensus-Evidence Patch Grouping (CEPG), which integrates heterogeneous FMs over jointly selected patch groups. FM-Specific Residual Evidence (FSRE) then identifies complementary evidence not adequately represented by these groups and refines the shared prediction. Both components operate on frozen FM features using slide-level supervision.

\subsection{Consensus-Evidence Patch Grouping}
\label{sec:cepg}

\noindent\textbf{Consensus-guided patch selection.}
To capture evidence from diverse tissue morphologies, we introduce $G$ learnable group prototypes, each comprising $H$ heads. Given PCA-reduced patch features $\mathbf{x}_n^m\in\mathbb{R}^{d}$, an FM-specific projection $\mathbf{q}_n^m=\mathrm{LN}(W_m\mathbf{x}_n^m+\mathbf{b}_m)$ uses layer normalization~\cite{ba2016layernorm} to adapt them to the downstream task. Each representation is divided into $H$ heads of dimension $d_h=d/H$, with shared prototypes $\boldsymbol{\pi}_{gh}\in\mathbb{R}^{d_h}$ and scaled dot-product relevance~\cite{vaswani2017attention}.

\input{tables/classification_5fm}

For each group $g$ and head $h$, we calculate patch relevance under individual FMs and aggregate their scores into a consensus:
\begin{equation}
\begin{aligned}
s_{ngh}^{m}
&=(\mathbf{q}_{nh}^{m})^\top\boldsymbol{\pi}_{gh}/\sqrt{d_h},\\
u_{ngh}
&=\sum_{m=1}^{M}w_m s_{ngh}^{m},
\quad \mathbf{w}=\mathrm{softmax}(\boldsymbol{\phi}).
\end{aligned}
\label{eq:consensus}
\end{equation}
Here, $\boldsymbol{\phi}\in\mathbb{R}^{M}$ is a learnable parameter vector initialized to zero and optimized under downstream classification supervision. The resulting weights adapt each FM's contribution to the task without requiring predefined encoder importance.

For each $(g,h)$, we select the top-$K$ patches using $\mathbf{A}_{gh}=\mathrm{TopKSoftmax}(\mathbf{u}_{gh})$, yielding a sparse routing tensor $\mathbf{A}\in\mathbb{R}^{N\times G\times H}$. Different heads may select different patches, while all FMs share identical patch indices and routing weights within each group and head. This establishes common tissue supports for subsequent feature fusion.

\noindent\textbf{Group-level evidence fusion.}
Each FM aggregates its features from the consensus-selected patches. The head-wise representations are concatenated and transformed by an FM-specific projection $V_m$, followed by weighted fusion:
\begin{equation}
\begin{aligned}
\mathbf{S}_{g}^{m}
&=V_m\left(\mathrm{Concat}_{h}
\left[\sum_n A_{ngh}\mathbf{q}_{nh}^{m}\right]\right),\\
\mathbf{t}_g
&=\sum_{m=1}^{M}w_m\mathbf{S}_{g}^{m}.
\end{aligned}
\label{eq:group_fusion}
\end{equation}
Here, $\mathbf{S}_{g}^{m},\mathbf{t}_g\in\mathbb{R}^{d}$. Notably, the same learnable FM weights govern both consensus selection and feature fusion, coupling \emph{where to look} with \emph{how to fuse}. This enables task-adaptive integration of heterogeneous representations over shared tissue supports without complex cross-FM interactions.

\noindent\textbf{Slide-level aggregation.}
The $G$ fused group evidence tokens are aggregated using the standard gated attention mechanism from ABMIL \cite{ilse2018attention}. Specifically, $\alpha_g=\mathrm{softmax}_g(f_{\mathrm{ABMIL}}(\mathbf{t}_g))$ yields the slide representation $\mathbf{z}_S=\sum_g\alpha_g\mathbf{t}_g\in\mathbb{R}^{d}$, followed by classification logits $\boldsymbol{\ell}_S=W_C\mathbf{z}_S+\mathbf{b}_C$.

\noindent\textbf{Consensus evidence optimization.}
The training objective of CEPG consists of three components: slide-level cross-entropy loss for WSI classification, auxiliary group-level supervision that applies slide labels to individual group predictions, and prototype diversity regularization to encourage distinct evidence representations across groups.

\subsection{FM-Specific Residual Evidence}
\label{sec:fsre}

While CEPG captures representative tissue evidence through cross-FM consensus, some discriminative cues emphasized by individual FMs may remain insufficiently represented. Simply introducing independent FM branches risks rediscovering the same evidence. We therefore introduce FM-Specific Residual Evidence (FSRE), which searches for complementary diagnostic evidence beyond the shared representation.

\noindent\textbf{Residual evidence construction.}
We first reconstruct individual patch features from the shared groups to identify information they fail to explain. Let $\widetilde{\mathbf{x}}_{nh}^{m}\in\mathbb{R}^{d_h}$ denote the fixed, dimension-reduced features of FM $m$. Reusing the consensus scores and shared routing from CEPG, we compute
\begin{equation}
\begin{aligned}
\boldsymbol{\mu}_{gh}^{m}
&=\sum_n A_{ngh}\widetilde{\mathbf{x}}_{nh}^{m},\\
\rho_{ngh}
&=\mathrm{softmax}_g(u_{ngh}/T_r),\\
\mathbf{e}_{nh}^{m}
&=\widetilde{\mathbf{x}}_{nh}^{m}
-\sum_g\rho_{ngh}\boldsymbol{\mu}_{gh}^{m}.
\end{aligned}
\label{eq:residual}
\end{equation}
Here, $\boldsymbol{\mu}_{gh}^{m}$ summarizes each FM's shared group features, while $\rho_{ngh}$ associates individual patches with the shared groups. The residuals $\mathbf{e}^{m}\in\mathbb{R}^{N\times H\times d_h}$ characterize information not adequately explained by the consensus, providing an FM-specific search space without an additional reconstruction network.

\noindent\textbf{Complementary residual evidence extraction.}
We introduce $J$ learnable residual prototypes for each FM, denoted by $\boldsymbol{\psi}_{jh}^{m}\in\mathbb{R}^{d_h}$. Unlike CEPG, these prototypes independently identify informative patches within each FM's residual feature space:
\begin{equation}
\begin{aligned}
\zeta_{njh}^{m}
&=(\mathbf{e}_{nh}^{m})^\top\boldsymbol{\psi}_{jh}^{m}/\sqrt{d_h},\\
\mathbf{B}_{jh}^{m}
&=\mathrm{TopKSoftmax}(\boldsymbol{\zeta}_{jh}^{m}),\\
\mathbf{P}_{j}^{m}
&=f_P\left(\mathrm{Concat}_{h}
\left[\sum_n B_{njh}^{m}\mathbf{e}_{nh}^{m}\right]\right).
\end{aligned}
\label{eq:residual_mining}
\end{equation}
Here, $\mathbf{B}^{m}\in\mathbb{R}^{N\times J\times H}$ contains FM-specific routing weights, and $f_P$ projects the selected residual features into complementary evidence tokens $\mathbf{P}_{j}^{m}\in\mathbb{R}^{d}$. The prototypes learn task-relevant residual patterns rather than simply selecting patches with large reconstruction errors.

\noindent\textbf{Low-rank residual refinement.}
We aggregate the residual tokens through mean pooling and the learned FM weights, obtaining $\overline{\mathbf{p}}=\sum_m w_m\frac{1}{J}\sum_j\mathbf{P}_{j}^{m}$. FSRE supplements the shared slide representation with an additive residual update~\cite{he2016resnet}, using a low-rank factorization for parameter efficiency~\cite{hu2022lora,mammoth2026}:
\begin{equation}
\begin{aligned}
\mathbf{z}_F
&=\mathbf{z}_S+UV\overline{\mathbf{p}},
\boldsymbol{\ell}_F
&=W_C\mathbf{z}_F+\mathbf{b}_C,
\end{aligned}
\label{eq:final_prediction}
\end{equation}
where $U\in\mathbb{R}^{d\times r}$ and $V\in\mathbb{R}^{r\times d}$ are learnable low-rank factors with $r\ll d$. This residual update incorporates complementary evidence into the shared representation while retaining the original classification head.

FSRE is optimized after freezing CEPG, using slide-level classification supervision together with auxiliary residual-token supervision and prototype diversity regularization. The residual update is initialized to zero, allowing the model to begin from the learned consensus prediction and progressively incorporate additional diagnostic evidence.
Similar to CEPG, the training objective of FSRE consists of slide-level cross-entropy loss, auxiliary residual-token supervision, and prototype diversity regularization.

\begin{figure*}[tp]
\centering
\includegraphics[width=\textwidth]{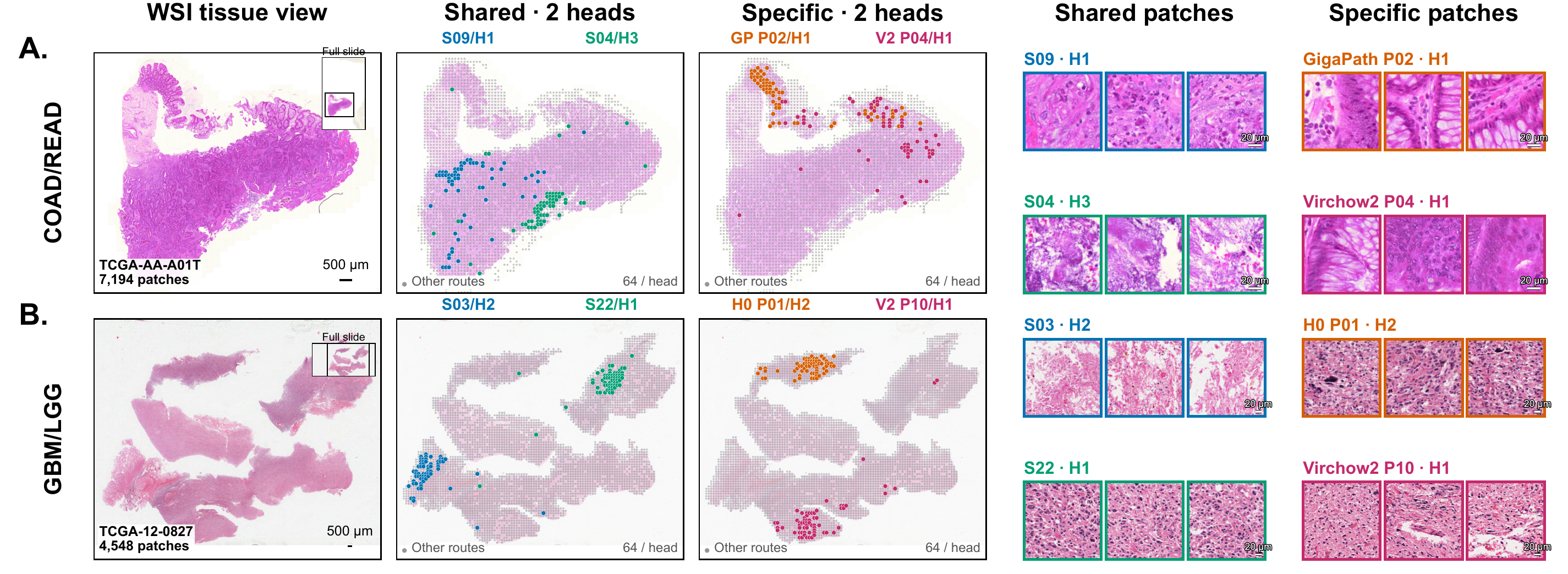}
\caption{\textbf{Shared and FM-specific tissue evidence.} (A)~A COAD/READ slide (TCGA-AA-A01T); (B)~a GBM/LGG slide (TCGA-12-0827). Each row shows the tissue view, two selected shared heads, two selected FM-specific residual heads, and tissue windows centered on their highlighted routing coordinates. Each displayed head selects 64 locations. Gray markers denote other routed locations; colored borders link the tissue windows to the corresponding heads. These are selected qualitative examples.}
\label{fig:shared_private_clustered}
\end{figure*}

\subsection{Evidence Stability Calibration}
\label{sec:esc}

Beyond classification accuracy, reliable WSI analysis requires uncertainty quantification to identify potentially unreliable predictions. CEPG organizes diverse tissue morphologies into representative evidence groups, each integrating heterogeneous FM representations over shared tissue supports. This motivates us to assess prediction reliability across different combinations of group-level evidence, rather than relying on a single aggregation.

We therefore introduce Evidence Stability Calibration (ESC), which performs group-level bootstrap-style resampling to quantify predictive uncertainty. Specifically, we randomly retain 90\% of the $G$ groups without replacement and repeat the process $B=100$ times. For each subset $\mathcal{G}^{(b)}$, the selected group tokens are re-aggregated through ABMIL attention, followed by classification and residual refinement. The resulting predictions are averaged:
\begin{equation}
\mathbf{p}^{(b)}=\mathrm{softmax}(\boldsymbol{\ell}_F^{(b)}),
\qquad
\overline{\mathbf{p}}=\frac{1}{B}\sum_{b=1}^{B}\mathbf{p}^{(b)}.
\label{eq:esc}
\end{equation}
The final prediction is $\hat{y}=\arg\max_c\bar{p}_c$, with uncertainty estimated as $u_{\mathrm{ESC}}=1-\max_c\bar{p}_c$. By aggregating predictions across diverse evidence combinations, ESC reduces reliance on individual tissue groups and provides more reliable confidence estimates without additional training.

%% file: tables/classification_5fm.tex
\begin{table*}[tp]
\centering
\footnotesize
\setlength{\tabcolsep}{3pt}
\renewcommand{\arraystretch}{1.0}
\fitTable{%
\begin{tabular}{@{}lrrrrrrr@{}}
\toprule
Dataset & ABMIL & nnMIL & MAMMOTH & ELF & MEC & MetaEncoder & \ours \\
\midrule
\multicolumn{8}{@{}l}{\textbf{Subtyping (BAcc $\uparrow$)}} \\
\addlinespace[1pt]
EBRAINS-12 & \scorestd{89.02}{1.18} & \scorestd{\underline{89.35}}{1.07} & \scorestd{89.24}{1.20} & \scorestd{88.66}{1.06} & \scorestd{88.19}{1.10} & \scorestd{88.89}{1.25} & \scorestd{\textbf{92.82}}{0.88} \\
EBRAINS-30 & \scorestd{73.46}{1.06} & \scorestd{74.83}{1.07} & \scorestd{\underline{76.27}}{0.96} & \scorestd{71.30}{1.09} & \scorestd{73.40}{1.02} & \scorestd{73.52}{1.13} & \scorestd{\textbf{78.95}}{0.90} \\
BRCA PAM50 & \scorestd{61.32}{1.96} & \scorestd{60.96}{2.18} & \scorestd{62.27}{1.99} & \scorestd{\underline{63.43}}{2.02} & \scorestd{61.77}{1.88} & \scorestd{62.23}{1.91} & \scorestd{\textbf{65.32}}{1.82} \\
KIDNEY & \scorestd{94.16}{1.02} & \scorestd{95.36}{0.73} & \scorestd{94.67}{0.91} & \scorestd{\underline{95.57}}{0.76} & \scorestd{94.13}{1.01} & \scorestd{93.30}{1.17} & \scorestd{\textbf{95.73}}{0.71} \\
SARC & \scorestd{60.59}{3.79} & \scorestd{59.15}{3.69} & \scorestd{\underline{61.77}}{3.71} & \scorestd{58.32}{3.61} & \scorestd{52.55}{3.28} & \scorestd{60.41}{3.70} & \scorestd{\textbf{63.70}}{3.11} \\
THCA & \scorestd{68.39}{3.04} & \scorestd{\underline{68.86}}{3.04} & \scorestd{68.15}{3.21} & -- & \scorestd{67.29}{3.30} & \scorestd{67.79}{2.73} & \scorestd{\textbf{73.64}}{2.91} \\
GBM/LGG & \scorestd{76.64}{1.70} & \scorestd{77.41}{1.84} & \scorestd{78.96}{1.53} & \scorestd{\underline{79.35}}{1.52} & \scorestd{75.76}{1.66} & \scorestd{77.32}{1.72} & \scorestd{\textbf{82.65}}{1.47} \\
ESCA/STAD & \scorestd{70.77}{2.26} & \scorestd{69.92}{2.23} & \scorestd{\underline{71.96}}{2.14} & -- & \scorestd{70.46}{2.21} & \scorestd{70.75}{2.19} & \scorestd{\textbf{76.62}}{1.88} \\
\midrule
\multicolumn{8}{@{}l}{\textbf{Biomarker prediction (AUROC $\uparrow$)}} \\
\addlinespace[1pt]
BRCA & \scorestd{84.34}{1.21} & \scorestd{83.84}{1.20} & \scorestd{\underline{85.15}}{1.24} & \scorestd{84.84}{1.18} & \scorestd{85.05}{1.24} & \scorestd{84.27}{1.20} & \scorestd{\textbf{85.21}}{1.73} \\
LUAD & \scorestd{59.24}{3.91} & \scorestd{61.10}{3.96} & \scorestd{58.56}{4.05} & \scorestd{\textbf{67.03}}{3.77} & \scorestd{61.21}{3.73} & \scorestd{58.00}{3.93} & \scorestd{\underline{65.78}}{3.79} \\
COAD/READ MSI & \scorestd{91.32}{3.12} & \scorestd{90.63}{3.11} & \scorestd{91.66}{3.09} & \scorestd{\underline{95.68}}{1.75} & \scorestd{94.25}{2.42} & \scorestd{93.80}{2.43} & \scorestd{\textbf{95.72}}{1.96} \\
\midrule
Avg & 75.39 & 75.58 & \underline{76.24} & 78.24$^{\dagger}$ & 74.91 & 75.48 & \textbf{79.65} \\
\bottomrule
\end{tabular}}
\caption{\textbf{5FM classification against MIL ensembles and fusion baselines.} Scores (\%): five-fold mean $\pm$ patient-bootstrap SD. Bold/underline: best/second-best; --: unavailable. Avg: equal-weight mean over 11 groups. $\dagger$: ELF uses nine groups and is excluded from Avg ranking.}
\label{tab:main}
\vspace{-3mm}
\end{table*}

%% file: sec/4_experiments.tex

\section{Experiments}
\label{sec:exp}

\subsection{Setup}
\label{sec:setup_exp}

\beheading{Datasets.}
We evaluate 15 tasks in 11 dataset groups, covering \emph{subtyping} and \emph{biomarker prediction}. The eight subtyping tasks are EBRAINS-12 and EBRAINS-30 (12 and 30 classes, respectively; 2,319 slides each)~\cite{roetzer2022ebrains}, and TCGA BRCA PAM50 (4 classes, 806 slides), KIDNEY (3 classes, 920 slides), SARC (6 classes, 597 slides), THCA (3 classes, 511 slides), GBM/LGG (4 classes, 1,572 slides), and ESCA/STAD (4 classes, 420 slides)~\cite{weinstein2013tcga}. The seven binary biomarker tasks comprise BRCA ER, PR, HER2, and TNBC status (800 unique slides across four tasks); LUAD EGFR and KRAS mutation status (255 unique slides across two tasks); and COAD/READ microsatellite instability (230 slides)~\cite{kather2019msi}. BRCA and LUAD tasks are grouped by cohort. The data are partitioned into five patient-level folds, with training and validation separated within each training partition.

\beheading{Features.}
Patches are embedded by five frozen PFMs: CONCH~v1.5~\cite{lu2024conch,ding2025titan}, UNI~\cite{chen2024uni}, GigaPath~\cite{xu2024gigapath}, H-optimus-0~\cite{saillard2024hoptimus0} and Virchow2~\cite{zimmermann2024virchow2}. For \ours, FM-specific PCA reduces patch features to a common dimension of 128, following \cref{sec:method_overview}. PCA is fitted only on the training slides within each fold.

\input{tables/classification_3fm_4fm}

\beheading{Performance metrics.}
We report balanced accuracy (BAcc; mean per-class recall)~\cite{brodersen2010balanced} for \emph{subtyping} and the area under the receiver operating characteristic curve (AUROC)~\cite{fawcett2006roc} for \emph{biomarker prediction}. BRCA and LUAD report the equal-weight mean AUROC of their four and two constituent tasks, respectively. Higher values are better; all scores are percentages.

\beheading{Uncertainty quantification metrics.}
We report expected calibration error (ECE; ten equal-width confidence bins)~\cite{guo2017calibration} and correctness-detection AUC (AUC-C; confidence scores with correct predictions as positives)~\cite{hendrycks2017baseline}. Lower ECE and higher AUC-C are better; both are reported as percentages.

\input{tables/uncertainty_5fm}

\beheading{Evaluation and variability.}
We report the mean classification score across five test folds, with standard deviations estimated from 2\,000 patient-level bootstrap resamples within folds~\cite{efron1979bootstrap}.

\beheading{Baselines.}
We compare two groups of multi-FM fusion baselines, with all foundation encoders frozen. \emph{Prediction-level fusion baselines} comprise ABMIL~\cite{ilse2018attention} (gated-attention MIL), MAMMOTH~\cite{mammoth2026} (slot routing with low-rank experts), and nnMIL~\cite{luo2025nnmil} (adaptive MIL with patch and feature sampling). For each method, we apply the MIL aggregator to each FM's features separately and fuse the resulting slide logits by averaging across FMs.

\emph{Dedicated fusion baselines} comprise ELF~\cite{luo2026elf} (multi-FM slide representations with logistic regression), MetaEncoder~\cite{gao2026metaencoder} (patch-level feature fusion), and MEC~\cite{chen2026mec} (expert-based consensus fusion). The 3FM/4FM comparisons include the three prediction-level fusion baselines; 5FM includes both groups, totaling six baselines. ELF is omitted for THCA and ESCA/STAD due to pretraining overlap.

\subsection{WSI Classification performance}
\label{sec:main}

\Cref{fig:shared_private_clustered} shows that patches selected by the same displayed head share similar morphology, while different heads capture diverse tissue patterns. Within each shared group and head, all FMs aggregate features from the same patches, enabling complementary representations to be fused over common tissue supports. FM-specific residual heads further recover evidence beyond the shared groups.

With five FMs, \ours achieves the highest score on all eight subtyping tasks and two of the three biomarker groups (\cref{tab:main}). Its 11-group mean of 79.65 exceeds all MIL ensembles, MEC, and MetaEncoder. Notably, it also outperforms ELF, despite ELF's pretrained multi-FM slide representations: on the same nine eligible groups, \ours achieves 80.65 versus 78.24. These results highlight the effectiveness of learning fusion over shared and complementary tissue evidence.

The advantage holds across different numbers of FMs (\cref{tab:fm34_supp}). With three, four, and five FMs, \ours achieves mean scores of 79.08, 79.55, and 79.65, respectively, consistently surpassing the corresponding MIL ensembles. This consistency supports the broad applicability of our fusion strategy across the evaluated encoder combinations.

\subsection{Uncertainty Calibration Performance}
\label{sec:confidence}
\label{sec:uncertainty}

\begin{figure*}[tp]
\centering
\includegraphics[width=0.9\textwidth]{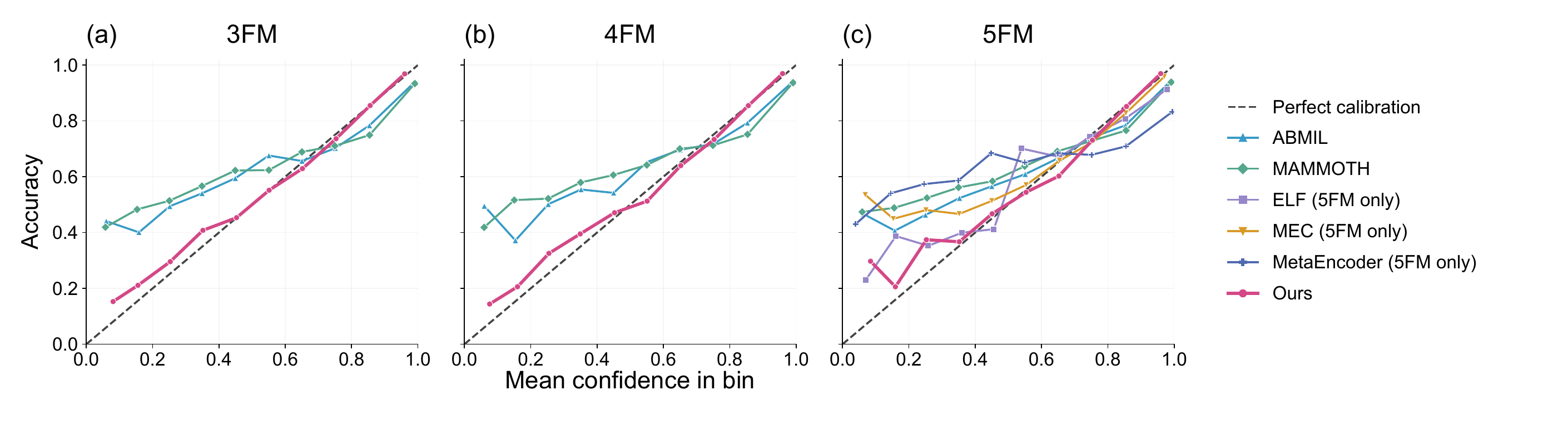}
\caption{\textbf{Calibration with three, four, and five foundation models on nine common dataset groups (13 tasks).} Every curve uses the same groups, excluding THCA and ESCA/STAD because ELF has no eligible evaluation results for these groups. Each point shows weighted mean confidence and empirical accuracy within one of ten equal-width bins; the dashed line denotes perfect calibration. Groups receive equal weight, with equal constituent-task, fold, and seed weights within each group. ELF, MEC, and MetaEncoder are displayed only for 5FM. The curve labeled Ours corresponds to \ours.}
\label{fig:calibration_345fm}
\end{figure*}

\Cref{tab:uncertainty} shows that \ours achieves the best overall uncertainty quantification among the compared methods, with the lowest mean ECE (7.39\%) and highest mean AUC-C (83.89\%) on the nine common dataset groups. Across all eleven groups, it leads in ECE on eight and AUC-C on seven. This advantage also holds across the 3FM, 4FM, and 5FM configurations in \cref{fig:calibration_345fm}, supporting reliable calibration and correctness detection with different encoder combinations.

By integrating complementary FM representations within shared tissue supports, each evidence group captures discriminative information, while different groups represent diverse tissue morphologies. ESC further leverages this diversity by aggregating predictions across different combinations of evidence groups, reducing reliance on individual tissue regions. The consistent improvements in ECE and AUC-C demonstrate the effectiveness of group-level evidence aggregation for reliable uncertainty quantification.

\input{sec/ablation_fold0}

%% file: tables/classification_3fm_4fm.tex
\begin{table*}[tp]
\centering
\footnotesize
\setlength{\tabcolsep}{2pt}
\renewcommand{\arraystretch}{1.0}
\fitTable{%
\begin{tabular}{@{}lrrrr@{\hspace{10pt}}rrrr@{}}
\toprule
& \multicolumn{4}{c}{3FM (CONCH~v1.5, UNI, H-optimus-0)} & \multicolumn{4}{c}{4FM (CONCH~v1.5, UNI, H-optimus-0, Virchow2)} \\
\cmidrule(lr){2-5}\cmidrule(l){6-9}
Dataset & ABMIL & nnMIL & MAMMOTH & \ours & ABMIL & nnMIL & MAMMOTH & \ours \\
\midrule
\multicolumn{9}{@{}l}{\textbf{Subtyping (BAcc $\uparrow$)}} \\
EBRAINS-12 & \scorestd{89.12}{1.06} & \scorestd{\underline{89.26}}{1.07} & \scorestd{89.07}{1.08} & \scorestd{\textbf{92.10}}{0.88} & \scorestd{88.96}{1.07} & \scorestd{88.84}{1.03} & \scorestd{\underline{89.89}}{1.04} & \scorestd{\textbf{92.73}}{0.85} \\
EBRAINS-30 & \scorestd{73.12}{1.06} & \scorestd{73.22}{1.11} & \scorestd{\underline{75.64}}{1.02} & \scorestd{\textbf{78.32}}{0.90} & \scorestd{74.41}{1.06} & \scorestd{75.30}{1.08} & \scorestd{\underline{76.17}}{0.99} & \scorestd{\textbf{78.20}}{0.92} \\
BRCA PAM50 & \scorestd{61.81}{2.03} & \scorestd{\underline{62.07}}{2.19} & \scorestd{60.84}{2.01} & \scorestd{\textbf{65.11}}{1.88} & \scorestd{62.60}{2.03} & \scorestd{\underline{63.26}}{2.16} & \scorestd{63.17}{2.01} & \scorestd{\textbf{64.48}}{1.83} \\
KIDNEY & \scorestd{94.35}{1.01} & \scorestd{\underline{95.41}}{0.71} & \scorestd{94.37}{0.95} & \scorestd{\textbf{95.76}}{0.66} & \scorestd{94.42}{0.98} & \scorestd{\underline{95.39}}{0.73} & \scorestd{94.69}{0.89} & \scorestd{\textbf{95.48}}{0.69} \\
SARC & \scorestd{58.92}{3.63} & \scorestd{58.94}{3.63} & \scorestd{\underline{59.94}}{3.62} & \scorestd{\textbf{61.85}}{3.37} & \scorestd{60.92}{3.34} & \scorestd{60.04}{3.67} & \scorestd{\underline{61.10}}{3.66} & \scorestd{\textbf{63.64}}{3.20} \\
THCA & \scorestd{67.40}{3.25} & \scorestd{\underline{69.98}}{2.82} & \scorestd{69.56}{3.27} & \scorestd{\textbf{73.40}}{2.93} & \scorestd{68.24}{3.14} & \scorestd{68.12}{2.78} & \scorestd{\underline{69.46}}{3.31} & \scorestd{\textbf{74.67}}{2.76} \\
GBM/LGG & \scorestd{76.14}{1.79} & \scorestd{75.80}{1.75} & \scorestd{\underline{78.73}}{1.59} & \scorestd{\textbf{80.53}}{1.64} & \scorestd{77.55}{1.66} & \scorestd{77.56}{1.92} & \scorestd{\underline{79.36}}{1.56} & \scorestd{\textbf{81.99}}{1.51} \\
ESCA/STAD & \scorestd{\underline{73.11}}{2.22} & \scorestd{71.63}{2.24} & \scorestd{71.79}{2.10} & \scorestd{\textbf{75.87}}{1.86} & \scorestd{\underline{72.98}}{2.28} & \scorestd{71.43}{2.21} & \scorestd{72.96}{2.15} & \scorestd{\textbf{76.38}}{1.89} \\
\midrule
\multicolumn{9}{@{}l}{\textbf{Biomarker prediction (AUROC $\uparrow$)}} \\
BRCA & \scorestd{83.86}{1.22} & \scorestd{83.07}{1.19} & \scorestd{\underline{84.31}}{1.23} & \scorestd{\textbf{84.96}}{1.21} & \scorestd{83.98}{1.20} & \scorestd{84.01}{1.18} & \scorestd{\textbf{84.86}}{1.23} & \scorestd{\underline{84.78}}{1.19} \\
LUAD & \scorestd{58.35}{4.20} & \scorestd{58.75}{3.92} & \scorestd{\underline{59.74}}{3.80} & \scorestd{\textbf{64.56}}{4.32} & \scorestd{58.30}{3.93} & \scorestd{\underline{60.77}}{3.93} & \scorestd{60.15}{3.66} & \scorestd{\textbf{66.39}}{3.91} \\
COAD/READ MSI & \scorestd{92.13}{2.65} & \scorestd{\underline{93.71}}{4.13} & \scorestd{91.07}{3.16} & \scorestd{\textbf{97.41}}{1.25} & \scorestd{89.81}{3.48} & \scorestd{89.66}{3.73} & \scorestd{\underline{90.63}}{3.27} & \scorestd{\textbf{96.29}}{1.66} \\
\midrule
Avg & 75.30 & 75.62 & \underline{75.91} & \textbf{79.08} & 75.65 & 75.85 & \underline{76.59} & \textbf{79.55} \\
\bottomrule
\end{tabular}}
\caption{\textbf{3FM/4FM fusion classification against MIL ensembles.} Metrics and notation follow \cref{tab:main}; rankings are within each FM configuration.}
\label{tab:fm34_supp}
\end{table*}

%% file: tables/uncertainty_5fm.tex
\begin{table*}[tp]
\centering
\scriptsize
\setlength{\tabcolsep}{2pt}
\renewcommand{\arraystretch}{0.95}
\fitTable{%
\begin{tabular}{@{}l*{12}{r}@{}}
\toprule
Dataset & \multicolumn{2}{c}{ABMIL} & \multicolumn{2}{c}{MAMMOTH} & \multicolumn{2}{c}{ELF} & \multicolumn{2}{c}{MEC} & \multicolumn{2}{c}{MetaEncoder} & \multicolumn{2}{c}{\ours} \\
\cmidrule(lr){2-3}\cmidrule(lr){4-5}\cmidrule(lr){6-7}\cmidrule(lr){8-9}\cmidrule(lr){10-11}\cmidrule(l){12-13}
 & ECE $\downarrow$ & AUC-C $\uparrow$ & ECE $\downarrow$ & AUC-C $\uparrow$ & ECE $\downarrow$ & AUC-C $\uparrow$ & ECE $\downarrow$ & AUC-C $\uparrow$ & ECE $\downarrow$ & AUC-C $\uparrow$ & ECE $\downarrow$ & AUC-C $\uparrow$ \\
\midrule
EBRAINS-12 & 3.41 & 90.06 & 3.24 & 91.04 & 4.20 & \underline{91.54} & \underline{3.09} & 86.08 & 26.26 & 80.74 & \textbf{3.03} & \textbf{93.09} \\
EBRAINS-30 & 5.57 & 85.06 & 6.73 & 83.07 & \textbf{3.68} & \underline{85.76} & 5.31 & 78.93 & 11.55 & 82.25 & \underline{5.22} & \textbf{86.64} \\
BRCA PAM50 & 11.27 & \underline{76.58} & 13.20 & 75.32 & 17.64 & 75.88 & \underline{8.85} & 73.86 & 38.38 & 70.39 & \textbf{8.72} & \textbf{78.57} \\
KIDNEY & 4.48 & 91.27 & 4.13 & \textbf{92.90} & \textbf{2.36} & 83.17 & \underline{3.11} & 91.21 & 8.53 & 85.08 & 3.32 & \underline{91.75} \\
SARC & 15.57 & \underline{73.11} & 17.00 & 72.71 & 18.78 & 70.36 & \underline{15.27} & 72.58 & 34.38 & 71.89 & \textbf{13.33} & \textbf{74.56} \\
THCA & 10.86 & 75.76 & 13.66 & \underline{76.43} & -- & -- & \underline{10.47} & 74.43 & 21.50 & 74.08 & \textbf{7.96} & \textbf{81.07} \\
GBM/LGG & 5.68 & 85.49 & 6.55 & \underline{85.51} & 9.56 & 79.92 & \underline{5.11} & 84.85 & 24.58 & 76.22 & \textbf{4.14} & \textbf{86.85} \\
ESCA/STAD & 12.77 & 76.18 & 13.30 & \underline{80.39} & -- & -- & \underline{11.06} & 74.00 & 18.13 & 78.36 & \textbf{9.04} & \textbf{82.63} \\
BRCA (4 tasks) & 10.09 & 76.64 & 11.97 & 76.72 & 10.48 & \textbf{81.35} & \underline{6.67} & 77.48 & 26.46 & 68.72 & \textbf{5.65} & \underline{80.13} \\
LUAD (2 tasks) & 20.37 & 66.19 & 22.05 & 66.40 & 13.84 & \textbf{77.62} & \textbf{11.79} & 73.05 & 27.83 & 63.80 & \underline{12.88} & \underline{74.28} \\
COAD/READ MSI & \underline{11.96} & \textbf{89.34} & 12.29 & 87.87 & 19.80 & 83.76 & 12.43 & 83.20 & 13.07 & 82.83 & \textbf{10.17} & \underline{89.11} \\
\midrule
Mean (9 common) & 9.82 & \underline{81.53} & 10.80 & 81.28 & 11.15 & 81.04 & \underline{7.96} & 80.14 & 23.45 & 75.77 & \textbf{7.39} & \textbf{83.89} \\
\bottomrule
\end{tabular}}
\caption{\textbf{5FM uncertainty quantification across methods.} ECE $\downarrow$ and AUC-C $\uparrow$ in \%. Bold/underline: best/second-best; --: unavailable. Mean: equal-weight average over nine common groups.}
\label{tab:uncertainty}
\end{table*}

%% file: sec/ablation_fold0.tex
\subsection{Ablations}
\label{sec:ablation}

\beheading{Protocol.}
For the component ablations in \cref{tab:ablation}, we evaluate five-FM fusion on EBRAINS-30 and KIDNEY using five-fold cross-validation. We report balanced accuracy (BAcc) for each dataset; Avg.\ is the equal-weight mean of their five-fold scores.

\input{tables/ablation_main}
\input{tables/ablation_counts}

\beheading{Aggregation granularity.}
\Cref{tab:ablation} compares four aggregation strategies: averaging slide logits, fusing dense patch features, fusing independently selected FM-specific groups, and fusing shared consensus groups. In the specific-only variant, each FM uses its own prototypes to select patch groups, and the resulting group representations are ensembled without cross-FM consensus selection. This yields 84.99 Avg., exceeding logit-level ABMIL (83.81) and dense patch-level fusion (83.16). CEPG alone further improves Avg.\ to 86.43, outperforming specific-only groups by 1.44 points and the additional fusion baseline MEC (83.77). The strongest result among these four strategies comes from shared consensus fusion, supporting the importance of aligning \emph{which tissue evidence to aggregate} across FMs before combining their representations.

\beheading{Residual evidence refinement.}
Adding FSRE to CEPG raises Avg.\ from 86.43 to 87.34, improving both EBRAINS-30 and KIDNEY. Replacing residual inputs with full features reduces Avg.\ to 86.94. Together, these comparisons support both supplementing shared evidence with FM-specific information and explicitly isolating what the shared groups leave unexplained.

\beheading{Adaptive FM weighting.}
Replacing learned FM weights with uniform weights yields 87.02 Avg., compared with 87.34 for the full model. The improvement on both datasets suggests that adapting encoder contributions to the task provides an additional benefit beyond the choice of aggregation granularity.

\beheading{Evidence resampling for calibration.}
On EBRAINS-30, enabling ESC's group-level bootstrap-style resampling improves AUC-C by 1.6 percentage points and reduces ECE by 0.4 percentage points relative to inference without resampling. These gains support group evidence as an effective basis for uncertainty calibration: shared representations provide diverse tissue evidence features, while resampling their group combinations assesses predictive uncertainty across complementary evidence subsets. \textit{This connects the benefits of structured group evidence to both accurate prediction and calibrated confidence.}

\beheading{Hyperparameter sensitivity.}
\Cref{tab:prototype_counts} retains the original fold0/seed0 sweeps, averaged over EBRAINS-30, KIDNEY, and the seven-task BRCA group. With $J=12$ fixed, increasing shared groups from $G=30$ to $42$ raises Avg.\ from 83.96 to 85.10, followed by a slight decrease at $G=44$. This suggests that additional consensus groups help represent diverse tissue evidence, with diminishing benefit at higher capacity. With $G=30$ fixed, varying residual prototypes from $J=6$ to $20$ yields 83.86--84.27 Avg., a spread of less than 0.5 points. This comparatively flat response suggests limited sensitivity to residual capacity in this sweep.

%% file: tables/ablation_main.tex
\begin{table}[t]
\centering
\footnotesize
\captionsetup{font=footnotesize}
\setlength{\tabcolsep}{2.6pt}
\renewcommand{\arraystretch}{1.02}
\fitTable{%
\begin{tabular}{@{}lrrr@{}}
\toprule
Variant & E30 & Kid. & Avg. \\
\midrule
\multicolumn{4}{@{}l}{\textbf{Full CoFuse-MIL (reference)}} \\
\ours & 78.95 & 95.73 & 87.34 \\
\midrule
\multicolumn{4}{@{}l}{\textbf{Fusion granularities}} \\
Logit-level (ABMIL) & 73.46 & 94.16 & 83.81 \\
Dense patch-level & 72.48 & 93.83 & 83.16 \\
MEC & 73.40 & 94.13 & 83.77 \\
Group-level (specific only) & 75.63 & 94.35 & 84.99 \\
CEPG only (w/o FSRE) & 77.96 & 94.89 & 86.43 \\
\midrule
\multicolumn{4}{@{}l}{\textbf{FSRE: residual refinement}} \\
Full features (w/o residuals) & 78.36 & 95.51 & 86.94 \\
\midrule
\multicolumn{4}{@{}l}{\textbf{CEPG: FM re-weighting}} \\
Uniform $w_m$ & 78.56 & 95.48 & 87.02 \\
\bottomrule
\end{tabular}}
\caption{\textbf{Fusion baselines and module ablations.} Five-fold BAcc (\%). E30: EBRAINS-30; Kid.: KIDNEY. Avg.: equal-weight mean of the two dataset scores.}
\label{tab:ablation}
\end{table}

%% file: tables/ablation_counts.tex
\begin{table}[t]
\centering
\footnotesize
\captionsetup{font=footnotesize}
\setlength{\tabcolsep}{2pt}
\renewcommand{\arraystretch}{1.0}
\fitTable{%
\begin{tabular}{@{}lrrrrr@{}}
\toprule
\multicolumn{6}{@{}l}{\textbf{CEPG: shared groups $G$}} \\
\midrule
$G$ & \textbf{30} & 36 & 40 & 42 & 44 \\
Avg. & 83.96 & 84.00 & 84.64 & 85.10 & 84.81 \\
\bottomrule
\end{tabular}}
\par\vspace{3pt}
\fitTable{%
\begin{tabular}{@{}lrrrrrrrr@{}}
\toprule
\multicolumn{9}{@{}l}{\textbf{FSRE: residual prototypes per FM $J$}} \\
\midrule
$J$ & 6 & 8 & 10 & \textbf{12} & 14 & 16 & 18 & 20 \\
Avg. & 83.92 & 84.15 & 83.86 & 83.96 & 84.11 & 84.27 & 84.14 & 83.99 \\
\bottomrule
\end{tabular}}
\caption{\textbf{Sensitivity to shared groups $G$ and residual prototypes per FM $J$.} Avg.\ BAcc (\%) equally averages EBRAINS-30, KIDNEY, and BRCA (mean over seven tasks). Vary $G$ at $J=12$ and $J$ at $G=30$; bold: defaults.}
\label{tab:prototype_counts}
\end{table}

%% file: sec/5_conclusion.tex
\section{Conclusion}
\label{sec:conclusion}

In this work, we presented \algname{}, a consensus-guided multi-FM fusion framework for reliable WSI classification. By introducing patch groups as an intermediate fusion granularity, Consensus-Evidence Patch Grouping (CEPG) captures diverse tissue evidence while integrating heterogeneous FM representations over shared tissue supports. This design enables different FMs to contribute complementary diagnostic evidence from the same representative tissue regions, rather than relying on independent predictions or dense patch-level interactions. FM-Specific Residual Evidence (FSRE) further supplements the shared consensus with additional discriminative evidence overlooked by the group-level representations. Evidence Stability Calibration (ESC) averages predictions over randomly retained subsets of shared groups, using the maximum averaged probability as confidence. Experiments across 15 tasks in 11 dataset groups demonstrate accurate predictions with significant performance improvements, with the best uncertainty calibration and correctness detection among the compared methods on their nine common dataset groups. 

%% file: sec/llm_usage.tex
\section*{LLM Usage Statement}
OpenAI ChatGPT and Codex supported manuscript preparation and revision, as well as software implementation and debugging. Illustrative elements in conceptual figures were produced with OpenAI image-generation tools. Responsibility for all scientific claims, reported experimental results, references, and the final manuscript rests entirely with the authors.